# Topological control of entanglement handedness via bound states in the continuum

Hamdi Barkaoui[1*], Qinghai Song[1,2,3*]

1. Ministry of Industry and Information Technology Key Lab of Micro-Nano Optoelectronic Information System, Guangdong Provincial Key Laboratory of Semiconductor Optoelectronic Materials and Intelligent Photonic Systems, Harbin Institute of Technology, Shenzhen 518055, P. R. China.

2. Pengcheng Laboratory, Shenzhen 518055, P. R. China.

3. Collaborative Innovation Center of Extreme Optics, Shanxi University, Taiyuan 030006, Shanxi, P. R. China.

Corresponding emails: * hamdi@hit.edu.cn , qinghai.song@hit.edu.cn;

## Abstract

We show theoretically that a polarization vortex in momentum space can control the handedness of an entangled state shared by two distant quantum emitters. In a $C_4$-symmetric photonic crystal, the topological charge of a bound state in the continuum (BIC) constrains the azimuthal phase of its coupling to a circularly polarized emitter. Tuning the emitters between BICs of opposite charge reverses the spatial phase winding of their quantum coherence. The resulting differential winding of two full turns is invariant under any position-dependent rephasing common to both channels.

Entanglement between spatially separated quantum emitters is a fundamental resource for quantum information processing and quantum networks [1,2]. Direct dipole–dipole interactions, however, decay rapidly with distance, making efficient coupling between distant emitters challenging [3]. Engineered photonic environments can overcome this limitation by mediating interactions over distances spanning many wavelengths [4–8]. The complex phase of these interactions determines the relative phase between components of an entangled state. In larger emitter networks, the spatial distribution of these coupling phases governs interference between excitation pathways and influences collective quantum states [9–13]. Winding phases of the dipolar interaction have been predicted near photonic Dirac cones [14,15], yet whether the quantized topological charge of a photonic mode can determine this winding remains an open question.

Bound states in the continuum (BICs) offer a promising platform for addressing this question. Although embedded within the radiation continuum, ideal BICs remain perfectly confined [16–18]. Their Bloch modes extend across the periodic lattice, while nearby finite-wavevector modes can retain long radiative lifetimes [19–21]. Recent proposals for BIC-mediated long-range interactions and entanglement in nonlocal metasurfaces [22] and giant-atom systems [23,24] have primarily exploited these properties. However, symmetry-protected BICs at the $\Gamma$ point of photonic crystal slabs are also polarization singularities in momentum space [25,26]. Although the BIC itself does not radiate, the far-field polarization of nearby leaky modes exhibits a quantized winding as the in-plane wavevector encircles $\Gamma$, characterized by an integer topological charge [27,28].

Here, we show that in a $C_4$-symmetric photonic crystal, the topological charge of a BIC constrains the azimuthal phase winding of the coupling between circularly polarized emitters and the photonic mode. This phase dependence is transferred to the effective interaction between emitters and consequently to their quantum coherence. By employing two spectrally distinct BICs with opposite topological charges, we demonstrate opposite winding directions of the two-emitter coherence, enabling mode-selective reversal of entanglement handedness.

The proposed photonic platform consists of a square array of silicon rods on a silica substrate, with air above [Fig. 1(a)]. By adjusting the rod radius and height, we obtain two symmetry-protected BICs associated with the transverse-electric (TE) and transverse-magnetic (TM) bands at telecommunication wavelengths, separated by only 6 nm [Fig. 1(b)]. Their quality factors increase as the in-plane wavevector approaches $\Gamma$ and exceed $10^9$ at $\Gamma$ [Fig. S1(a)] [29].

Despite their spectral proximity, the two BICs carry opposite topological charges [Fig. 1(c)]. As the in-plane wavevector encircles $\Gamma$, the far-field polarization of the TE mode rotates in the same direction, forming a vortex with $q = +1$, whereas that of the TM mode rotates in the opposite direction, forming an antivortex with $q = -1$. These charges are constrained by the rotational symmetry of the corresponding modes [25,30] and are robust against small symmetry-preserving perturbations.

Consider two $\sigma^+$ emitters, one initially excited and the other in its ground state, exchanging an excitation through one of the BIC bands. The single-excitation component of the state can be written as $|\Psi(t)\rangle = c_1(t)|eg\rangle + c_2(t)|ge\rangle$. In a common laboratory phase convention, the relative phase contains a propagation-dependent contribution and an angular term $q(\varphi_1 - \varphi_2)$, where $\varphi_i$ denotes the azimuthal position of emitter $i$ around its host rod. With emitter 1 fixed, the relative phase therefore winds as emitter 2 moves around its rod [Fig. 1(d)]. We refer to the direction of this spatial phase winding as the handedness of the entangled state. Tuning the emitter transition between the TE and TM channels reverses this handedness. Since the in-plane electric field of both modes vanishes on the rotation axis, we position the emitters at $r_0 = r/2$, where both modes exhibit strong in-plane fields [inset of Fig. 1(a)]. A height of 20 nm above the rods maintains near-field coupling while allowing room for a thin passivating dielectric layer that may reduce spectral diffusion [31].

We first consider a single $\sigma^+$ emitter. Its coupling to a BIC mode is determined by the circular component of the modal electric field at the emitter position, $g_+ = (E_x - iE_y)/\sqrt{2}$. Figure 2(a) shows the phase of $g_+$ calculated from the unit-cell eigenmodes as the emitter moves around the rod axis at a fixed radius $r_0$. Over one revolution, the phase decreases by $2\pi$ for TE and increases by $2\pi$ for TM. In both cases, it closely follows $-q\varphi$.

This behavior follows from the rotational symmetry of the crystal. Since each BIC is nondegenerate and the crystal has mirror symmetry, a quarter-turn maps the mode onto itself up to a sign $\lambda = \pm 1$ [25]. Under the same rotation, the circular component of the electric field acquires a factor $e^{-i\pi/2}$. The emitter–mode coupling therefore satisfies

$$g_+(\varphi + \pi/2) = \lambda e^{-i\pi/2}\, g_+(\varphi). \tag{1}$$

The coupling phase thus decreases by 90° per quarter-turn for the TE mode ($\lambda = +1$) and increases by 90° for the TM mode ($\lambda = -1$). The simplest form consistent with Eq. (1) is

$$g_+(\varphi) \simeq |g_+|\, e^{-iq\varphi}, \qquad e^{-i(q-1)\pi/2} = \lambda. \tag{2}$$

The lowest-order solutions, $q = +1$ for TE and $q = -1$ for TM, coincide with the topological charges of the far-field polarization vortices. More generally, $C_4$ symmetry restricts the angular Fourier components of $g_+$ to harmonics $e^{-im\varphi}$ with $m \equiv q \pmod 4$. Symmetry alone therefore fixes the winding only modulo four. In the present design, the $m = q$ harmonic accounts for more than 99% of the coupling weight in each mode, justifying Eq. (2) [29].

For a $\sigma^-$ transition, the circular component acquires the opposite rotational factor $e^{+i\pi/2}$, reversing the coupling-phase winding. For an emitter with spin index $\sigma = \pm 1$, the dominant coupling thus follows $g_\sigma \propto e^{-i\sigma q\varphi}$. The winding direction is therefore set by the product $\sigma q$ of spin and charge.

An emitter tuned near a BIC couples to finite-wavevector modes of the same band [Fig. 1(b)]. These modes largely retain the angular field profile of the $\Gamma$-point BIC. Both bands disperse downward away from $\Gamma$, so the emission rate into each band drops sharply above its BIC frequency [Fig. 2(b)]. At 192.7 THz, just below the TE BIC, the TE channel ($q = +1$) accounts for almost all the emission into the two bands. At 193.5 THz, just below the TM BIC, the emission rate into the TM channel ($q = -1$) is about 12 times that into the TE channel. With the BICs separated by 6 nm, tuning the transition wavelength by only a few nanometers switches the dominant channel.

For two $\sigma^+$ emitters, the effective photon-mediated coupling takes the form

$$K_{21} \propto g_+(\varphi_2)\, g_+^*(\varphi_1)\, F(R) \propto e^{iq(\varphi_1 - \varphi_2)}\, F(R). \tag{3}$$

The propagation factor $F(R)$ depends on the separation $R$ between the rod axes and is independent of the emitter azimuthal angles. Equation (3) follows from the Bloch-mode expansion of the electromagnetic Green tensor [32,33] under two conditions [29]. A single BIC band must dominate the coupling, and its modes must retain the angular field profile of the $\Gamma$-point BIC over the relevant range of wavevectors. With emitter 1 fixed, the angular contribution to the phase of $K_{21}$ is $-q\varphi_2$. As emitter 2 moves around its rod, the phase winds in opposite directions for the two channels.

To test Eq. (3), derived for an infinite photonic crystal, we perform full three-dimensional simulations of a finite $11 \times 11$ array of rods. Emitter 1 is fixed above the central rod at $\varphi_1 = 0$, and we evaluate the coupling $K_{21}$ at 32 equally spaced angular positions of emitter 2 around each of 15 surrounding rods. We define the winding number of the coupling phase with a minus sign so that Eq. (3) gives

$$W_K = -\frac{1}{2\pi} \oint \frac{\partial \arg K_{21}}{\partial \varphi_2} d\varphi_2 = q. \tag{4}$$

Provided $K_{21}$ remains nonzero along the loop, $W_K$ is an integer invariant under a constant rephasing of either emitter. At 192.7 THz, just below the TE BIC, 13 of the 15 rods exhibit $W_K = +1$. At 193.5 THz, just below the TM BIC, all 15 rods exhibit $W_K = -1$, at separations ranging from one to five lattice periods [Fig. 3(a)]. For the rod at $(4,0)$, four periods away along $x$, the phase follows $-q\varphi_2$ for both channels [Fig. 3(b)]. The azimuthally averaged coupling magnitude is about 9 (TE) and 12 (TM) times its value at the off-resonant control frequency of 175.5 THz.

Using the finite-array couplings, we calculate the two-emitter dynamics with emitter 1 initially excited and emitter 2 in its ground state [29]. At $\varphi_2 = 270°$, Eq. (3) predicts angular phase contributions of $+90°$ for TE and $-90°$ for TM, giving the maximum separation of $180°$. The concurrence [34] peaks at 0.09 for TE and 0.17 for TM, compared with 0.025 at the control frequency [Fig. 3(c)]. In the weak-coupling limit, the maximum concurrence is $C_{max} \simeq 2|K_{21}|/(e\Gamma)$, reached at $t = 1/\Gamma$ [29].

We follow the relative phase between $|eg\rangle$ and $|ge\rangle$ through the complex coherence $Z = 2c_1^* c_2$. At short times, $Z \simeq -2iK_{21}t$, so that the coherence inherits the winding of the coupling phase. At the delay of maximum TE concurrence, $t = 0.21/\Gamma_0$, $Z$ encircles the origin once as $\varphi_2$ increases by $2\pi$, clockwise for TE and counterclockwise for TM [Fig. 1(d)]. Its magnitude equals the concurrence and remains nonzero throughout both loops [Fig. S3] [29]. The individual windings refer to a common laboratory phase frame. A position-dependent rephasing of emitter 2 shifts both windings by the same integer, leaving their difference unchanged. For all seven emitter pairs examined in the Supplemental Material [29], the differential coherence $D = Z_{\mathrm{TM}} Z_{\mathrm{TE}}^{*}$ has a winding of $q_{\mathrm{TE}} - q_{\mathrm{TM}} = +2$. The reversal therefore cannot be removed by any local phase convention common to both channels.

Since the selection rule in Eq. (1) relies on fourfold rotational symmetry, we examine how fabrication imperfections affect the winding of the emitter–mode coupling. We replace each circular cross section by an ellipse of equal area and 2% ellipticity, with its long axis along $x$ or at $45°$ to $x$ [Fig. 4(a)]. This deformation lowers the point-group symmetry from $C_{4v}$ to $C_{2v}$, allowing the two BICs of opposite charge to mix [35]. We define the winding purity as the fraction of the coupling weight in the original angular harmonic $m = q$ [29]. For elongation along $x$, the purity is 97.4% for TE and 94.1% for TM. Rotating the ellipses by $45°$ increases these values to 99.9% and 98.2%, respectively. A two-mode model with coupling proportional to ellipticity describes the mixing for elongation along $x$ and predicts a purity above 90% up to 3.5% ellipticity. The 6 nm spectral separation thus allows the emitter to access both channels while limiting their mixing.

Following excitation of emitter 1 alone, the concurrence and individual populations depend only on the magnitudes of the state amplitudes and cannot reveal the reversal of handedness. We therefore propose a phase-sensitive measurement in which two phase-locked laser spots [36,37] drive emitters 1 and 2 with Rabi amplitudes $\Omega$ and $\Omega e^{i\chi}$, respectively [Fig. 4(b)]. We record the population imbalance $I = \frac{n_1 - n_2}{n_1 + n_2}$ as a function of the relative phase $\chi$. Interference between the direct drive of each emitter and the field mediated by the other produces fringes in $I(\chi)$ whose positions depend on the coupling phase. Figure 4(c) shows the predicted fringes for the emitter pair of Fig. 3, with emitter 2 at $\varphi_2 = 315°$. Tuning the emitters from the TE to the TM channel shifts the fringe by approximately $100°$. This shift alone cannot determine the sign of $q$. It includes both the reversal of the angular contribution $q(\varphi_1 - \varphi_2)$ and the change in the propagation phase of $F(R)$, which varies rapidly near finite-size resonances.

At fixed frequency, comparing two angular positions of emitter 2 on the same rod eliminates the propagation phase. An angular displacement $\Delta\varphi_2$ then shifts the fringe by $-q\Delta\varphi_2$ modulo $360°$. From $\varphi_2 = 45°$ to $315°$, the expected shifts are $+90°$ for TE and $-90°$ for TM. The simulations reproduce the predicted sign for six of seven pairs at 192.7 THz and all seven at 193.5 THz [29].

As we sample eight equally spaced positions in order of increasing $\varphi_2$, the fringe phase winds once clockwise for TE and once counterclockwise for TM. The measured winding of the coupling phase thus allows us to infer the handedness of the entangled state without full two-emitter tomography. This requires a fixed $\sigma^{+}$ basis and a common laboratory phase reference for both drives.

In conclusion, we have shown that the topological charge of a BIC determines the dominant winding of the photon-mediated coupling phase between two quantum emitters. In the present design, the lowest-order harmonic gives $W_K = q$. The two-emitter coherence inherits this spatial phase winding. Tuning the emitter transition between two BICs of opposite charge therefore reverses the handedness of the entangled state without changing the emitter positions. This reversal persists in a finite photonic crystal, while the underlying emitter–mode coupling retains its dominant winding under moderate symmetry breaking.

Our proposed measurement with two phase-locked drives would reveal this reversal and allow the emitters to probe the BIC charge locally. Frequency-selective control of the coupling phase could enable the preparation of phase-structured entangled states in integrated quantum photonic circuits. The same principle may extend to BICs of higher charge and larger emitter ensembles.

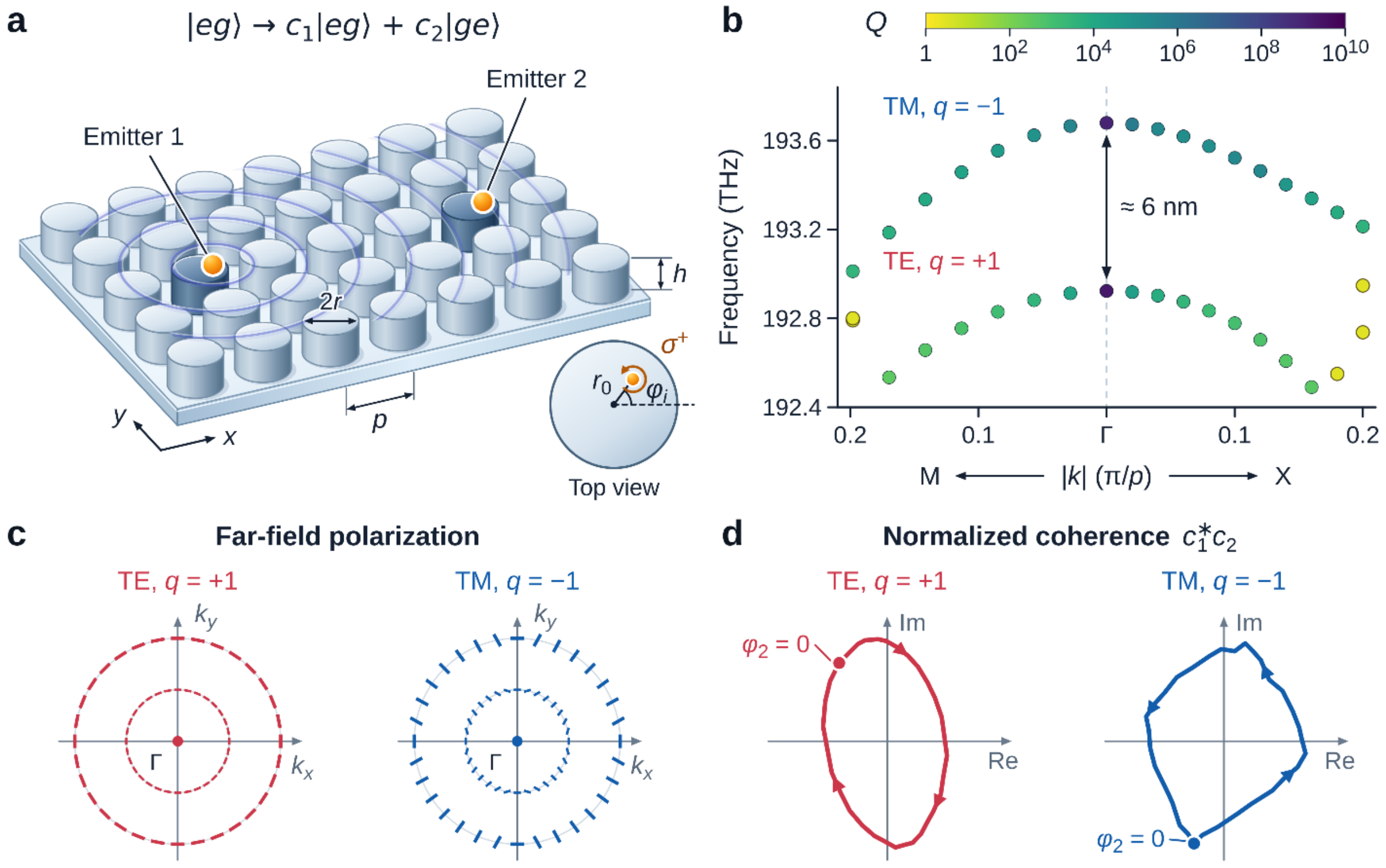

**Figure 1.** (a) Two $\sigma^+$ emitters (orange) lie 20 nm above a square array of silicon rods on $SiO_2$, with $p = 850$ nm, $r = 323$ nm, and $h = 416.5$ nm. Wavefronts illustrate excitation exchange via the BIC band. The inset defines the radial displacement $r_0 = r/2$ and azimuth $\varphi_i$. (b) Band structure near $\Gamma$, colored by the quality factor $Q$. The TE ($q = +1$) and TM ($q = -1$) BICs are separated by approximately 6 nm. (c) Far-field polarization orientations at $|\boldsymbol{k}| = 0.05\pi/p$ and $0.10\pi/p$. (d) Two-emitter coherence $c_1^* c_2$ at $t = 0.21/\Gamma_0$ with $\varphi_1 = 0$. Dots mark $\varphi_2 = 0$ and arrows indicate increasing $\varphi_2$. Each loop is normalized to its maximum modulus. Figure S3 shows $Z = 2c_1^* c_2$ without normalization.

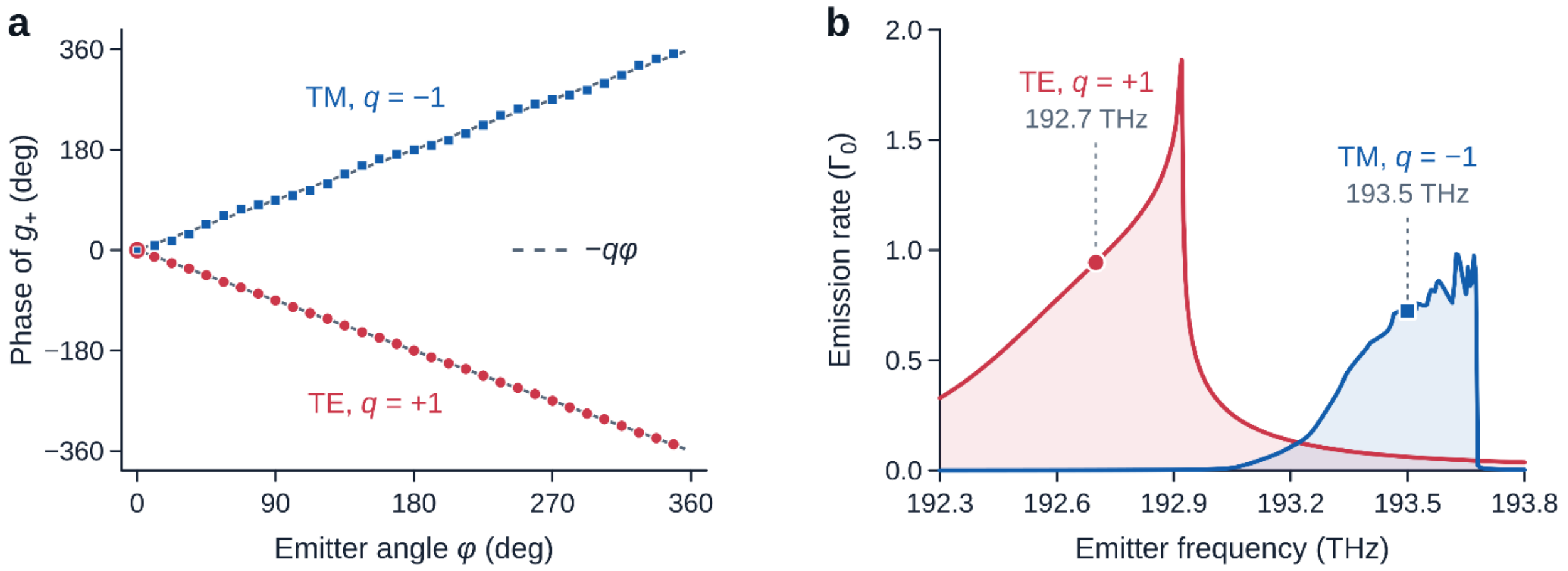

**Figure 2.** (a) Phase of the emitter–mode coupling $g_+$ as a $\sigma^+$ emitter moves around the rod axis at $r_0 = r/2$. Dashed lines show $-q\varphi$. (b) Emission rates into the TE and TM bands, integrated over $|\boldsymbol{k}| \leq 0.2\pi/p$ and normalized to the free-space decay rate $\Gamma_0$. Symbols mark the frequencies used in Fig. 3(a).

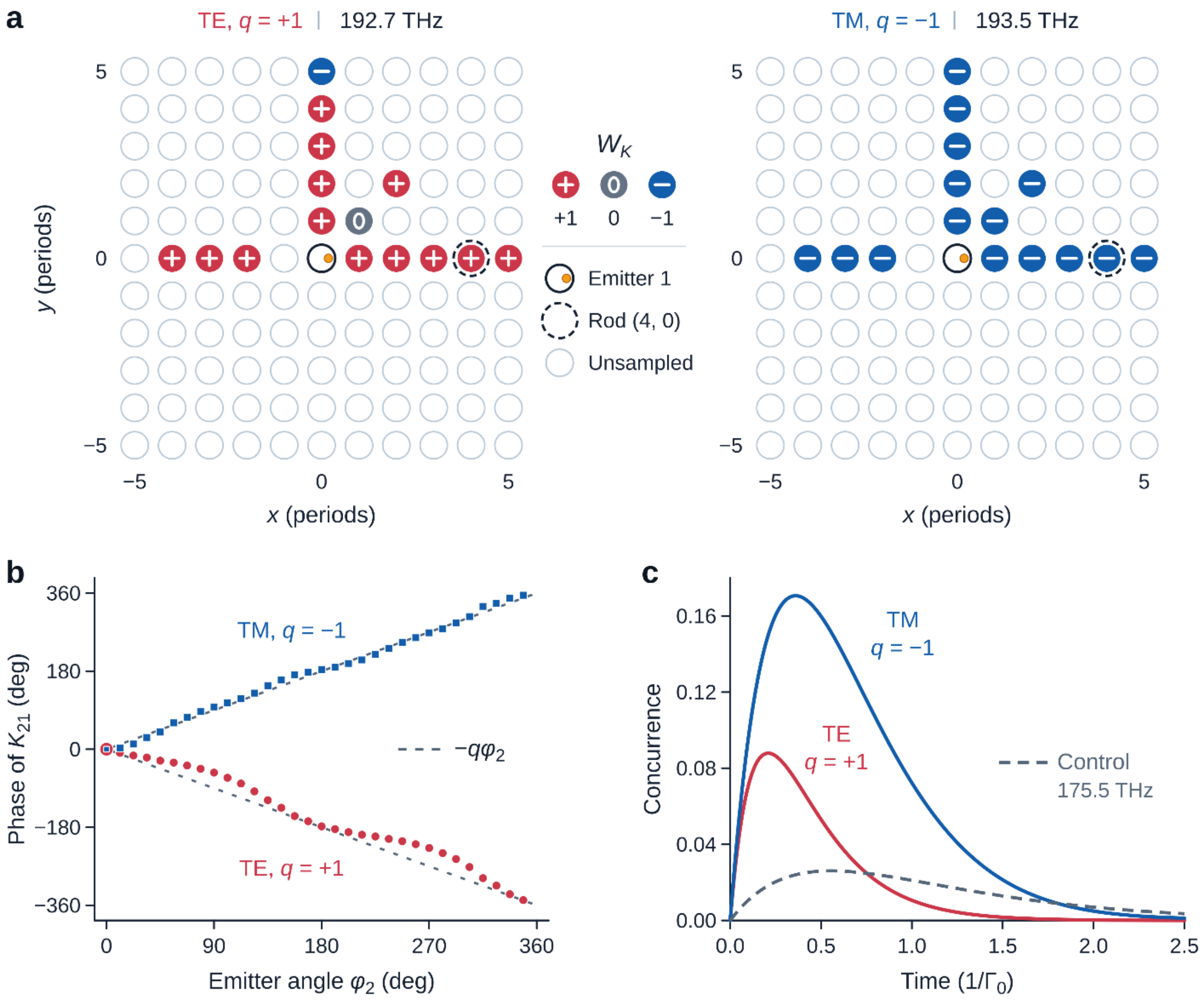

**Figure 3.** (a) Winding number $W_K$ of the coupling phase around 15 rods in the $11 \times 11$ crystal, obtained from full-wave simulations. Emitter 1 (orange) is fixed above the central rod at $\varphi_1 = 0$. Panels (b) and (c) refer to rod $(4,0)$ (dashed circle). (b) Phase of $K_{21}$ referenced to $\varphi_2 = 0$. Dashed lines show $-q\varphi_2$. (c) Concurrence following excitation of emitter 1, with emitter 2 at $\varphi_2 = 270°$. The dashed curve shows the 175.5 THz control.

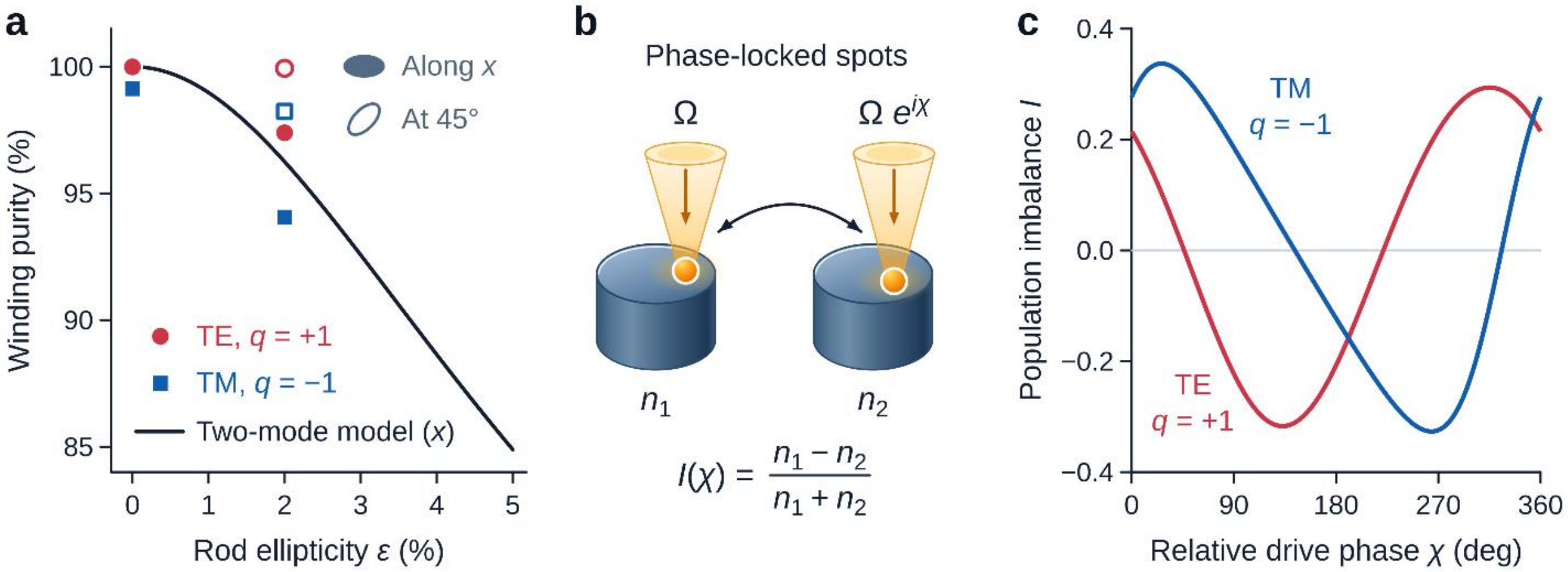

**Figure 4.** (a) Winding purity for rods elongated along $x$ (filled symbols) or at $45°$ (open symbols). The curve shows the two-mode prediction for elongation along $x$. **(b)** Proposed measurement with phase-locked drives of Rabi amplitudes $\Omega$ and $\Omega e^{i\chi}$. **(c)** Predicted population imbalance $I$ versus relative drive phase $\chi$ for emitter 2 at $\varphi_2 = 315°$ on rod $(4,0)$. Both weak drives are detuned by $\Gamma/2$ below the emitter transition.